\pdfoutput=1
\documentclass[sigconf]{acmart}

\AtBeginDocument{%
  }

\copyrightyear{2027}
\acmYear{2027}
\setcopyright{cc}
\makeatletter\@ifundefined{setcctype}{}{\setcctype{by-nc-nd}}\makeatother
\acmConference[TEI '27]{Twenty-first International Conference on Tangible, Embedded, and Embodied Interaction}{January 24--27, 2027}{Lisbon, Portugal}
\acmBooktitle{Twenty-first International Conference on Tangible, Embedded, and Embodied Interaction (TEI '27), January 24--27, 2027, Lisbon, Portugal}
\acmDOI{10.1145/3830006.3874585}
\acmISBN{979-8-4007-2848-8/2027/01}
\begin{document}

\title[PermeaSense: Liquid-Metal Deformable On-Body Interfaces]{PermeaSense: Toward a Studio-Ready Fabrication Pipeline and Toolkit for Liquid-Metal Deformable On-Body Interfaces}

\author{Sark Pangrui Xing}
\email{sark.xing@connect.polyu.hk}
\orcid{0000-0002-2273-4772}
\affiliation{%
  \department{School of Design}
  \institution{The Hong Kong Polytechnic University}
  \city{Hong Kong SAR}
  \country{China}
}

\author{Zhengtao Ma}
\email{zhengtao.ma@hdr.qut.edu.au}
\orcid{0009-0009-2775-4412}
\affiliation{%
  \department{School of Design}
  \institution{Queensland University of Technology}
  \city{Brisbane}
  \country{Australia}
}

\author{Le Fang}
\email{leonardo-le.fang@connect.polyu.hk}
\orcid{0000-0003-1860-4008}
\affiliation{%
  \department{School of Design}
  \institution{The Hong Kong Polytechnic University}
  \city{Hong Kong SAR}
  \country{China}
}

\author{Lai Wei}
\orcid{0000-0002-5476-5450}
\affiliation{%
  \department{Department of Language Science and Technology}
  \institution{The Hong Kong Polytechnic University}
  \city{Hong Kong SAR}
  \country{China}
}

\author{Stephen Jia Wang}
\email{stephen.j.wang@polyu.edu.hk}
\orcid{0000-0001-9835-9932}
\affiliation{%
  \department{School of Design}
  \institution{The Hong Kong Polytechnic University}
  \city{Hong Kong SAR}
  \country{China}
}

\renewcommand{\shortauthors}{Xing et al.}

\begin{abstract}
Prototyping wearables for deforming body sites, such as the neck, fingers, or
knee, requires conductors that stretch and conform to skin. While liquid metal
handles these movements, its fabrication depends on specialist lab routines
that are difficult to repeat in a design studio. PermeaSense adapts these
methods toward a studio-oriented fabrication pipeline and toolkit. Developing
wrist and knee probes across two making cycles, we examined conductive textiles,
elastomers, and four patterning routes alongside materials scientists,
producing readable waveforms for touch gestures and joint flexion. We addressed
two recurring studio obstacles: pure Galinstan beading on smooth polymers and
dense stencil sheets lifting in a laser cutter's airflow. Our four-step sequence
(design, cut, apply, laminate) pairs silver nanoparticle-modified Galinstan
with multi-layer laser-cut paper stencils and sealed polymer encapsulation. A
web generator splits dense meanders into three registerable stencil layers,
accompanied by fabrication notes and a narrow, inductively powered controller
verified for wireless bring-up. Cross-studio repeatability, electromechanical
and whole-stack permeability characterization, and wireless sensor readout
remain ongoing work to examine at TEI.
\end{abstract}



\begin{teaserfigure}
  \centering
  \includegraphics[width=\textwidth]{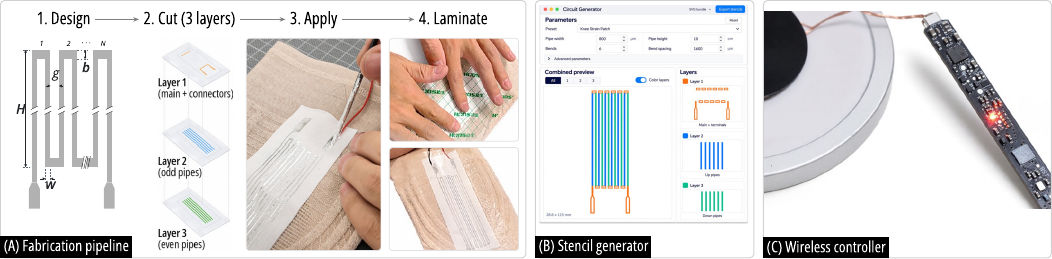}
  \caption{PermeaSense fabrication pipeline and toolkit.
  (A)~Four-step studio pipeline: parameterize a meander ($N$, $H$, $w$, $g$,
  $b$), laser-cut three separated stencil layers, brush silver
  nanoparticle-modified Galinstan through each layer, and laminate a sealed
  patch.
  (B)~Web stencil generator (Knee Strain Patch preset) exporting three
  registerable SVG masks.
  (C)~Narrow 41.7~mm $\times$ 5.27~mm nRF52832 controller verified for
  inductive power and LED bring-up (wireless sensor readout remains ongoing).}
  \Description{Three framed side-by-side panels illustrating the PermeaSense
  fabrication pipeline and toolkit. Panel A shows a four-step horizontal
  pipeline from left to right: 1. Design (meander schematic labeled with N, H,
  w, g, b), 2. Cut (three stacked isometric stencil layers in orange, blue, and
  green), 3. Apply (hands brushing silver liquid-metal paste through a paper
  stencil), and 4. Laminate (sealing with medical polyurethane film and holding
  the finished knee patch). Panel B shows the web Circuit Generator interface
  with parameters, combined color-coded meander preview, and three separated
  layer cards. Panel C shows the narrow 41.7 by 5.27 millimeter black nRF52832
  circuit board with a lit red LED beside an inductive wireless charging pad.}
  \label{fig:teaser}
\end{teaserfigure}

\maketitle

\section{Introduction}

Designing soft wearables for body sites that bend, stretch, or deform---from neck
flexion and finger joints to subtle touch against the skin---demands conductors
that remain compliant under repeated strain \cite{nittala2018multi,markvicka2019electrodermis,pourjafarian2021bodystylus,nittala2022epidermal}.
Liquid metal offers that conductivity without stiffening the joint
\cite{tokuda2021flowcuits}, yet patterning and encapsulating it typically relies
on tacit materials-lab routines \cite{wei2024revolutionizing,ershad2023wearable}
that do not translate cleanly to a design studio. We encountered this gap while
developing two contrasting worn probes: a compliant watch strap to detect
delicate touches, and an elastic knee brace to track joint flexion during
movement. Unlike our related application-driven system SyncKnee
\cite{ma2025intelligent}, which targets personalized osteoarthritis motion and
swelling monitoring with electrospun styrene-butadiene-styrene (SBS) and liquid-metal sensors,
PermeaSense focuses on abstracting those fabrication routines into a low-cost
prototyping pipeline and toolkit that designers can adapt across body sites
using tools a studio actually has.

A previous knitted-wristband project, CapSenseBand \cite{xing2026capsenseband},
had already shown us one limit of e-textiles \cite{pouta2022woven,li2025plugnplay}.
A computerized mill can produce a careful conductive structure, but the stitch
program, the bed setup, and the machine itself are a poor match for an afternoon
of changes. We went looking for a conductor we could pattern with a laser
cutter, a stencil, and a soldering iron, and for a controller small enough to
live on the strap or the brace.

That search put a designer in a materials lab, and the mismatch was immediate
\cite{koelle2022bioplastics,benabdallah2025chaotic}. On one side, epidermal
materials research pushes new formulations \cite{miyamoto2017inflammationfree,zhou2020gaspermeable,chen2023wet}
and treats a practiced sequence---wetting a liquid metal, choosing a mesh,
setting a heat press---as background. On the other, a design studio runs on
laser cutting, screen and stencil printing, basic soldering, and Arduino. The
techniques in the middle, the ones a lab can take for granted, were exactly the
ones we needed if a liquid-metal trace was going to become a wearable we could
revise.

PermeaSense is the pair of outcomes that making produced. The first is a set of
liquid-metal sensing probes for the wrist and the knee. While the generator
treats other bending and stretching sites---such as fingers or the neck---as
changes in span and bend count, we examine the pipeline through these two built
probes. The second, which we did not set out to build as a separate product, is
a studio-oriented toolkit that packages the lab sequence into three things a
studio can pick up: a web stencil generator (Section~\ref{sec:generator}), fabrication notes from the trials,
and a narrow wireless controller. Extending our earlier Research through Design
practice on crafting interactive materiality \cite{zimmerman2007research,xing2023puffy},
we treat fabrication failures not merely as engineering defects, but as material
evidence that directly shapes on-body interaction decisions---where a sensor
can sit, how a laminated stack feels against skin, and which parts should be
disposable versus reusable.

Because this is a work-in-progress contribution, we keep the boundary between
built artifacts and open evaluation explicit. Completed work includes two
material-exploration cycles, benchtop-read wrist and knee probes, the
three-layer web stencil generator, initial fabrication notes, and a fabricated
controller verified for Serial Wire Debug (SWD) programming and inductive LED power. Ongoing and
untested work includes quantitative electromechanical characterization,
whole-stack permeability measurement, end-to-end wireless sensor readout on the
controller, and testing cross-studio transferability with other designers,
which may be further explored through a TEI poster or demonstration.

The paper follows that sequence. We describe the two exploration cycles and the
four-step making order they converged on. We then introduce the toolkit and
walk through its use. We close with three reflections we want to put next to
the objects at TEI: writing a known fabrication failure into the tool, reading
permeability across the whole laminated stack, and letting the skin-contact
film and the controller age on different clocks.

\section{Related Work}

\subsection{On-Skin and Soft Wearable Prototyping}

On-skin work has steadily made more of a worn circuit available for design.
DuoSkin introduced accessible stencil-based fabrication of on-skin interfaces
using skin-friendly gold leaf \cite{kao2016duoskin}, while Multi-Touch Skin
supports custom-shaped touch sensors, PhysioSkin couples electrode fabrication
with body-site guidance, and BodyStylus supports freehand circuit design
directly on the body
\cite{nittala2018multi,nittala2020physioskin,pourjafarian2021bodystylus}.
ElectroDermis distributes rigid electronics through stretchable connections
on a textile substrate \cite{markvicka2019electrodermis}. More recently,
SkinLink makes circuit iteration an on-body activity through reconfigurable
circuit and trace modules \cite{ku2023skinlink}, while ecSkin advances low-cost
epidermal fabrication for sweat biomarker sensing \cite{panigrahy2024ecskin},
reflecting broader calls for accessible, breathable on-skin fabrication
\cite{nittala2022epidermal}. E-Orthosis augments
off-the-shelf orthoses with electronics \cite{yang2023orthosis}, providing a
close precedent for building a knee probe around an existing support. In a
closely related application-focused line of work, SyncKnee demonstrates an
intelligent wearable system using electrospun SBS and eutectic gallium--indium
strain sensors for personalized knee motion and swelling monitoring in
osteoarthritis care \cite{ma2025intelligent}; PermeaSense complements that
clinical application by prioritizing a low-cost, studio-accessible patterning
pipeline and prototyping toolkit that designers can adapt across body sites.

Recent textile systems offer different ways to make and connect a sensing
surface. BioWeave combines sweat-sensing threads with two- and
three-dimensional woven structures for different body locations
\cite{zhu2023bioweave}. SweatSkin packages paper- and polymer-based
microfluidic fabrication into four methods, examined through technical
characterization, expert consultation, and a making workshop
\cite{lee2023sweatskin}. EmTex combines embroidered sensors, actuators, and
connectors with visual programming \cite{wang2023emtex}. Plug-n-play e-knit
uses a machine-knitted power and communication network with soft magnetic
connectors to let makers reposition sensing modules
\cite{li2025plugnplay}. Circuit2Yarn rolls copper-traced thermoplastic polyurethane (TPU) films and
surface-mount components into electronic yarns through a sequence of
cutting, assembly, rolling, and encapsulation \cite{zhao2026circuit2yarn},
while PileUp introduces a studio-accessible tufting workflow for soft,
volumetric e-textile interfaces \cite{choi2026pileup}.

These projects establish body adaptation, reconfiguration, and connections
between soft surfaces and electronics as design concerns. PermeaSense
examines those concerns through stencil-deposited liquid metal. The conductor
can be redrawn, but trace width, mask stability, encapsulation, and the
terminal joining it to a controller have to be worked out together. Our
wrist and knee probes let us follow those coupled decisions through making.

\subsection{Translating Material Lab Techniques into Design Practice}

Material-led HCI offers ways to carry specialist making into a studio.
Interactive Bioplastics contributes material formulations, fabrication
methods, and electrical characterization for prototyping soft devices
\cite{koelle2022bioplastics}. Stitch Samplers uses a craft format to teach
e-textile techniques in context, while work on weaving textile-form
interfaces, crafting bio-inspired interactive materiality (Puffy), and
negotiating machine-knitted wristbands through paper models (CapSenseBand)
uses stepwise visual guides, models, and physical swatches to support
decisions during making
\cite{jones2022stitch,buso2023weaving,xing2023puffy,xing2026capsenseband}.
These formats matter to our fabrication notes: a sample or a sequence of
photographs can show a failed deposit or a warped mask that a finished circuit
drawing leaves out.

ANISMA embeds shape-memory-alloy expertise in a layout editor, fabrication
workflow, driver board, and visual programming interface
\cite{messerschmidt2022anisma}. Designing Physical Interactions with
Triboelectric Material Sensing similarly brings material pairs, a mechanism
taxonomy, signal tools, and code templates into designer workshops
\cite{liu2025triboelectric}. Both give precedents for combining material
knowledge, software, and hardware in a toolkit. In tangible IoT prototyping,
ESPBoost likewise lowers technical barriers for designers by packaging wireless
connectivity, sensing and actuation, and power management into modular hardware
\cite{xing2021espboost}. Accounts of material-led
interdisciplinary collaboration also describe how samples and prototypes
help designers work across scientific, engineering, and craft practices
\cite{benabdallah2025chaotic}. We build on these approaches by documenting
how a collaboration with a materials lab changed our deposition and
lamination sequence, and how those changes informed the toolkit.

\subsection{From Circuit Geometry to Fabrication Workflows}

Stencil and screen printing of particle-modified liquid-metal pastes are well
established in materials science for epidermal and body-conformable electronics
\cite{wei2024revolutionizing,ershad2023wearable}. Within HCI, Flowcuits offers
a direct TEI precedent by combining a parametric stamp-design tool with
imprinting and sealing liquid metal in moldable substrates to make interactive
electrical components \cite{tokuda2021flowcuits}. More recent toolkits extend
liquid-metal making to recyclable 3D-printed circuits (DissolvPCB
\cite{yan2025dissolvpcb}) and cut-and-fold papercraft electronics using
liquid-metal-dyed paper-like fabric (LiqMetCraft \cite{zhang2026liqmetcraft}).
Whereas those workflows rely on reusable stamps, sacrificial PVA prints, or
pre-dyed sheets, our fabrication trials concern thin worn laminates and
laser-cut paper masks, where the mask itself must remain stable before the
conductor is deposited.

Recent fabrication systems show how such process knowledge can shape a tool.
MechSense integrates capacitive sensor geometry into rotating mechanisms,
generates files for multi-material printing, and provides calibration
software; its editor also generates a supporting layer to address poor
adhesion of the conductive filament \cite{alalawi2023mechsense}. Tandem
represents a fabrication workflow as an executable notebook that coordinates
design software, machine control, and manual interventions, with assertions
for possible mismatches between digital and physical states
\cite{tranoleary2024tandem}. Work on exploring and sharing 3D-printing
settings further treats process parameters as part of the design knowledge
that must travel with geometry \cite{subbaraman2025settings}, and Printegrated
Circuits similarly coordinates personal fabrication workflows that embed rigid
PCBs into custom-fabricated structures \cite{child2026printegrated}.

These works inform our decision to put the observed patterning limits into
the generator. Rather than proposing novel liquid-metal chemistry or circuit
architecture, PermeaSense contributes a studio-oriented process translation:
the screen-printing limit becomes a width warning, the lifting of dense film
and paper masks motivates the three-layer export, and a narrow form-factor
controller targets the physical seam where soft traces meet rigid electronics.
The reliability of this translation across other studios remains to be tested.

\section{Material Explorations and Fabrication Trials}
\label{sec:explorations}

\subsection{Exploratory Setup and First-Cycle Wristband Probes}

\begin{figure}[!htbp]
  \centering
  \includegraphics[width=\linewidth]{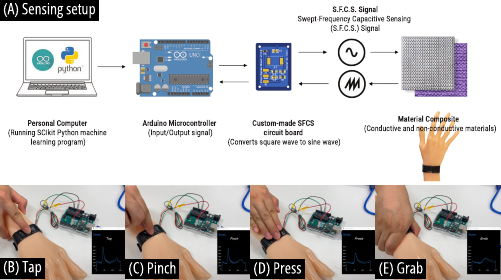}
  \caption{First-cycle baseline adapted from our prior swept-frequency
  microgesture setup (EmoSense~\cite{fang2023emosense}) on an early studio
  wristband probe. (A)~Tethered Arduino sensing chain from sample to desktop
  view, and readable waveforms for (B)~tap, (C)~pinch, (D)~press, and
  (E)~grab. These trials confirmed gesture feasibility while surfacing three
  bottlenecks---closed films, noisy stacked wiring, and benchtop readout
  hardware---that motivated PermeaSense's laminated liquid-metal traces and
  narrow controller.}
  \Description{A block diagram of a swept-frequency capacitive setup above
  four photographs in one row. Left to right: tap, pinch, press, and grab.
  Each shows a hand on a wristband and a waveform on a screen.}
  \label{fig:cycle1}
\end{figure}

Building on our prior swept-frequency capacitive microgesture system,
EmoSense~\cite{fang2023emosense}, we started with materials we could buy or
find in the studio and a sensing setup fast enough that a material change
showed up while we were still holding the sample. A swept-frequency capacitive
front end, built from an open schematic and connected to an Arduino Uno, drove
the samples while a desktop view plotted the returning waveform
(Fig.~\ref{fig:cycle1}A). Conductive yarn, silver and carbon, was sewn or laid
onto leather, knitted wool, fleece, and commercial watch straps. Tapes, from
office film to electrical tape, stood in as quick insulation. Covering a
conductor with a dielectric tightened the field, and the trace on the monitor
became more willing to move when a hand came near.

The first worn probe put that observation on a strap: four hand gestures---tap
(Fig.~\ref{fig:cycle1}B), pinch (Fig.~\ref{fig:cycle1}C), press (Fig.~\ref{fig:cycle1}D),
and grab (Fig.~\ref{fig:cycle1}E)---each left distinct temporal waveforms we could tell
apart by eye. That was enough to treat sensing as feasible for early design
exploration, though we have not yet carried out quantitative electromechanical
characterization (such as resistance-versus-strain curves, hysteresis, cyclic
bending durability, or sample-to-sample variance). More importantly, this
baseline exposed three practical bottlenecks that directly shaped the
subsequent liquid-metal pipeline and PermeaSense toolkit
(Section~\ref{sec:toolkit}): easy-to-laminate films---tapes, TPU, and cast
silicone---were closed against skin breathability; hand-wired layers piled onto
the strap introduced mechanical noise under wrist movement, calling for a
single-body laminated conductor (Section~\ref{sec:generator}); and tethering
the strap to a benchtop Arduino Uno (Fig.~\ref{fig:cycle1}A) motivated moving
readout hardware onto the narrow strap-mounted controller in
Section~\ref{sec:toolkit}.

\subsection{Second-Cycle Fabrication Trials}

\begin{figure}[!htbp]
  \centering
  \includegraphics[width=\linewidth]{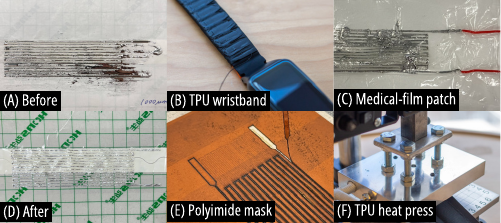}
  \caption{Material and fabrication trials. Left column: (A)~pure Galinstan
  leaves gaps on smooth polymer; (D)~the nanoparticle-modified paste holds a
  continuous pattern. The other panels show (B)~a TPU-laminated watch strap,
  (C)~a sealed medical-film patch, (E)~a laser-cut polyimide mask, and
  (F)~the TPU heat press.}
  \Description{Six photographs in a two-row, three-column grid. Top row:
  pure Galinstan with gaps, a laminated watch strap, and a sealed medical-film
  patch. Bottom row: modified Galinstan with continuous traces, a polyimide
  stencil, and a heat press.}
  \label{fig:trials}
\end{figure}

The second cycle moved to elastomers and a liquid conductor. We ran the
fabrication routes side by side, and compared what each one did to the trace
(Fig.~\ref{fig:trials}). The substrates were electrospun SBS, medical-grade
polyurethane film, TPU, polydimethylsiloxane (PDMS), and Ecoflex. SBS was open
and stretchable, and fragile enough that we treated it as short-wear. TPU
heat-laminated easily and was closed. PDMS could be cast thin. Ecoflex was the
soft, high-strain silicone. The conductor was Galinstan, a eutectic
gallium--indium alloy that stays liquid at room temperature.

Pure Galinstan beaded on smooth polyurethane. The surface tension held the
metal in disconnected drops, so a drawn or spread trace would not stay a
trace. With a materials collaborator we mixed conductive silver nanoparticles
into the alloy. The resulting paste disrupted that surface skin and wet the
film (Fig.~\ref{fig:trials}A,D). That modification is the conductor the later
probes and the toolkit assume; documenting its exact particle loading, deposit
thickness, and shelf stability across studio conditions remains part of our
ongoing fabrication notes rather than a fixed universal recipe.

\paragraph{Watch strap.}
We placed segmented conductors along a commercial strap
(Fig.~\ref{fig:trials}B), starting at the lug, with a small gap between
segments so the strap could still curve. A strip of black TPU went over them
and was heat-pressed until the film softened, locked the segments down, and
left a ridged sensing surface that stayed flexible. Because optimal heat-press
temperature, dwell time, and pressure vary with press hardware and TPU
thickness, we record them as studio-calibration notes rather than universal
setpoints. The route is fast, and the skin it makes is closed.

\paragraph{Medical-film stencil and on-body containment.}
We laser-cut a circuit into the paper liner of a transparent medical-grade
polyurethane dressing (such as 3M Tegaderm), peeled the cut paper to open the
adhesive channels, spread modified Galinstan into those channels, and sealed
the result with a second dressing. The sequence---cut, peel, fill,
seal---produced a thin conformal patch (Fig.~\ref{fig:trials}C) in which the
liquid-metal paste is fully encapsulated between two skin-safe polymer barriers
to prevent direct skin contact or leakage during wear. It is also where the
wetting problem was unmistakable: until the paste changed, the metal pulled
away from the polyurethane in patches.

\paragraph{Conductive patterning.}
We compared four ways of putting the metal down. Silk screens gave a
repeatable deposit, and in our meshes a trace narrower than about 600~$\mu$m
stacked in the screen instead of passing through. Stainless steel stencils
held their shape and took a fine line, and they asked for a high-power laser
we do not have as a studio default. A roller moved paste quickly and was hard
to keep even. Paper and polyimide stencils cut cleanly on an ordinary laser
cutter (Fig.~\ref{fig:trials}E), the machine a design school reliably has,
with power and speed tuned locally to avoid charring the paper stock. Paper
was the most accessible medium: inexpensive, easy to align, and free of
unpleasant cutting fumes. However, cutting a dense, continuous meander in
lightweight paper created delicate bridges that lifted and curled in the
cutter's exhaust airflow. That failure is why the generator in
Section~\ref{sec:generator} exports separated layers; quantifying deposit
thickness and electrical continuity across the overlap joints where sequential
layers meet remains ongoing work.

\paragraph{Encapsulation.}
Heat-pressed TPU (Fig.~\ref{fig:trials}F) and cast PDMS were the two seals we
kept comparing alongside medical dressings. All three routes isolate the
liquid-metal trace from skin contact to mitigate smearing or leakage, while
trading off mechanical compliance and handling durability. TPU is quick, tough,
and closed, and it can bond a trace to fabric or to a strap. PDMS can be cast
as a thin skin over the metal and stays compliant. Both change the stiffness
of the patch, and both cover area that an open substrate would have left free;
whole-stack permeability has not yet been measured on any of these completed
laminates.

\subsection{A Four-Step Making Sequence}

The trials settled into an order of work (Fig.~\ref{fig:teaser}A,
Fig.~\ref{fig:walkthrough}): design
the pattern, cut the mask, apply the liquid metal, and laminate. Design had
been redrawing meanders whenever the span changed. Cut was a knife, or a laser
for a mask we wanted twice. Apply was an eyeliner-style draw or a screen.
Laminate was a PDMS cast or a TPU press, chosen for stiffness and for how
closed the surface should be. The later wristband is one laminated body,
flexible enough for the arm, and steadier in the hand than the stacked first
probe. Two pieces were still missing. The stencil split had to be automatic,
because a dense one-piece film would not survive the laser. And the controller
had to sit on the wearable, because a benchtop Arduino was still on the other
end of the wires.

\section{The PermeaSense Toolkit and Its Use}
\label{sec:toolkit}

Our studio work started with a wearing situation, limited time, and familiar
tools: laser cutting, stencil printing, soldering, and Arduino. In the materials
lab, the work centered on formulations and fabrication techniques. Routine
steps, such as wetting a film or choosing a mask, often remained tacit. We
learned those steps through the trials in Section~\ref{sec:explorations}.

The toolkit carries that experience into the studio through a stencil
generator, a narrow controller, and fabrication notes. The generator keeps
the patterning limits from the trials in its warnings and layer exports;
the controller provides the connections and power circuitry the wearable
probes were built to meet (Fig.~\ref{fig:generator}B).

\subsection{Multi-Layer Stencil Generator}
\label{sec:generator}

\begin{figure*}[!htbp]
  \centering
  \includegraphics[width=\textwidth]{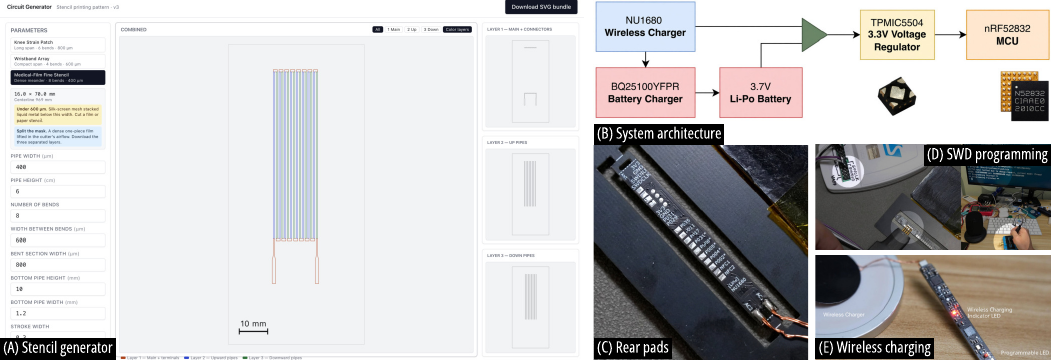}
  \caption{Stencil generator and 41.7~mm $\times$ 5.27~mm controller.
  (A)~Web generator on the medical-film preset showing process warnings and
  color-coded layers (orange: terminals/cross-runs; blue: upward pipes; green:
  downward pipes). (B)~Controller architecture (nRF52832, inductive power,
  sensing interfaces). (C)~Rear analog, power, and programming pads.
  (D)~SWD flashing. (E)~Inductive wireless charging running LED firmware.}
  \Description{Two columns spanning full page width. Left: browser screenshot
  of the web stencil generator showing parameters, warnings, combined meander,
  and three layer previews. Right: microcontroller system architecture above a
  rear-pad photograph beside stacked SWD-programming and wireless-charging
  photographs.}
  \label{fig:generator}
\end{figure*}

The generator is a publicly accessible web application\footnote{\url{https://stencil-generator.pages.dev}}
that replaces the redraw (Fig.~\ref{fig:generator}A). The designer sets pipe width and height, the
number of bends, the gap and the bend section, and the bottom terminal, or
picks a preset. Three presets cover the probes in this paper. Knee Strain
Patch is a long span, six bends, 800~$\mu$m pipe width. Wristband Array is
shorter, four bends, 600~$\mu$m. Medical-Film Fine Stencil is the dense case,
eight bends at 400~$\mu$m, the one that makes the layer split obvious.

The preview reports active size and an estimated centerline, and it carries
two limits from the trials. Below 600~$\mu$m our silk screens stacked the
paste, so the tool asks for a film or paper stencil. A dense gap, or six or
more bends, is where a one-piece paper or film mask lifted in the cutter's
airflow, so the tool asks for separated layers. The download bundles three SVG
masks, a combined reference, and a parameter log recording the geometric
inputs (pipe width and height, bend count, spacing between bends, bent-section
width, bottom terminal height and width, and stroke width), derived active
footprint and centerline length, and triggered process warnings. Layer~1 is
the cross-runs and terminals, layer~2 the upward pipes, and layer~3 the
downward pipes. To keep sequential deposits aligned, the generator exports
shared corner bounds and registration notches on each SVG layer. Machine- and
studio-specific parameters---such as local laser power/speed, heat-press
temperature and dwell pressure, paste preparation, and encapsulation steps---are
kept alongside the exports in the accompanying fabrication notes.

Beyond our built wrist and knee probes, these geometric parameters adapt to other
deforming body sites: a narrow, elongated span with fewer bends suits finger
flexion or throat movements, while wider runs accommodate major muscle groups.
A designer specifies the target span and bend geometry directly, and the generator
recalculates the trace width, clearance, and three-layer split. Figure~\ref{fig:walkthrough}A
shows the paper masks cut from one of those exports.

\subsection{A Narrow Wireless Controller}

The controller is a two-layer rigid board, 41.7~mm $\times$ 5.27~mm
(Fig.~\ref{fig:generator}C), sized to lie along a strap or patch. The top face
holds components for encapsulation, while the rear face exposes five analog channels,
power, and SWD pads. An nRF52832 MCU supplies Bluetooth Low Energy (BLE) and analog inputs
with 10~k$\Omega$ pull-down dividers. Power is handled by an NU1680 inductive
receiver, BQ25100 charger, and 3.3~V regulator, enabling cable-free operation from
commercial Qi pads (Fig.~\ref{fig:generator}D,E). At this work-in-progress stage,
the board is verified for SWD firmware flashing and inductive power driving its
on-board LED; integrating a liquid-metal probe onto the rear pads and streaming
live sensor readings over BLE remain ongoing work.

\subsection{Using the Toolkit on the Body}

The workflow follows the four-step sequence from Section~\ref{sec:explorations}:
parameterize the span in the generator, laser-cut the three masks, brush the
silver nanoparticle-modified liquid metal through each layer, and laminate with
medical polyurethane film, TPU, or PDMS to seal the conductor against skin
contact. The terminals are designed to bond to the controller's rear pads.

\begin{figure*}[!htbp]
  \centering
  \includegraphics[width=\textwidth]{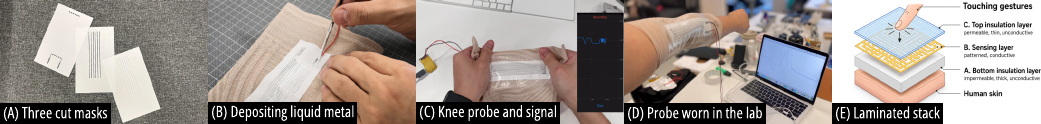}
  \caption{Toolkit workflow and laminated cross-section. (A)~Separated paper masks from the generator,
  (B)~liquid metal applied through a stencil, (C)~a knee meander on a support with its signal on a laptop,
  (D)~the probe worn in the lab, and (E)~exploded section through the stack: lower insulation (thick,
  impermeable), patterned conductor, and porous top film. Permeability must be evaluated across the
  laminated assembly rather than claimed from a single substrate.}
  \Description{Five panels in one row across full width: (A) three stencil masks, (B) liquid metal spread through a stencil, (C) knee support with a signal plot, (D) probe worn near a laptop, and (E) exploded diagram of the skin-contact laminated stack.}
  \label{fig:walkthrough}
\end{figure*}

Figure~\ref{fig:walkthrough} shows this fabrication and benchtop-readout
sequence. Cut paper masks include corner notches for registration
(Fig.~\ref{fig:walkthrough}A), and brushing paste sequentially builds traces
without disturbing wet runs (Fig.~\ref{fig:walkthrough}B). The knee meander's
flexion response is currently read via a benchtop laptop connection
(Fig.~\ref{fig:walkthrough}C,D), while the sealed wristband in
Fig.~\ref{fig:trials}B demonstrates tactile input; the 5.27~mm controller
supplies the form factor these surfaces are built to meet once BLE readout
firmware is integrated. Where a TEI poster or demonstration is held, visitors
may inspect the live generator, cut paper masks, controller hardware, and
pre-sealed multi-stage samples, avoiding open liquid-metal handling on site.

\section{Reflections}

\paragraph{Writing failure into the tool.}
Two failures from our patterning trials now sit inside the generator: below
600~$\mu$m silk screens stacked paste (triggering the width warning), and dense
single-piece masks lifted in cutter airflow (motivating the three-layer export).
A designer who has not stood by that cutter receives files that already respect
those limits. From an interaction-design perspective, these fabrication limits
also shape the expressive space of the wearable---governing trace density,
active sensing footprint, and how finely a surface can respond to localized
touch or joint flexion. At TEI, we want to explore which other material limits
can be compiled into software, and which remain craft knowledge learned through
hands-on work.

\paragraph{Permeability across the assembly.}
Electrospun SBS is porous, and gas permeability is a measured property of a
specified laminate \cite{miyamoto2017inflammationfree,zhou2020gaspermeable,chen2023wet}.
Our section drawing shows where permeability must be evaluated
(Fig.~\ref{fig:walkthrough}E): the top film (layer~C) is porous, while lower
insulation (layer~A), conductor (layer~B), adhesive, and sealed terminals each
cover area. Small rigid islands leave surrounding skin open, whereas an open
mat laminated shut loses breathability. Because we have not yet measured
water-vapor or gas permeability on completed assemblies, we do not claim
finished patches are breathable; permeability remains a whole-assembly trade-off
against mechanical protection and liquid-metal containment at the body site.

\paragraph{Gradient joints and split lifecycles.}
A circuit diagram treats connections as zero-dimensional nodes; on physical
patches, thickness, stiffness, and fabrication change abruptly between liquid
metal and the 5.27~mm board. Conductive adhesive makes electrical contact
without distributing strain, calling for a geometry gradient: widened terminal
pads, overlapping encapsulation, and placing the board away from peak flexion.
Designing around this seam directly shapes on-body placement and wearability,
steering rigid electronics onto flatter anatomical zones while leaving soft
traces over bending joints. This junction also separates two lifecycles:
sealed skin-contact films and dressings are short-wear consumables, while the
controller, coil, and battery form a reusable module.
\section{Conclusion}

PermeaSense adapts specialist liquid-metal techniques toward a studio-oriented
pipeline and toolkit for deformable on-body interfaces. Anchored by wrist and
knee explorations, the four-step sequence (design, cut, apply, laminate) pairs
silver nanoparticle-modified Galinstan with multi-layer laser-cut paper stencils
and double-sided polymer encapsulation. The web generator, fabrication notes,
and narrow wireless controller support rapid studio prototyping, while
electromechanical characterization, whole-stack permeability testing, and
end-to-end wireless sensor readout remain key next steps. At TEI, we may also
share the live generator, cut masks, pre-sealed multi-stage samples, and
controller hardware in a poster or demonstration setting to test cross-studio
transferability and gather hands-on feedback.

\begin{acks}
We thank Prof.~Zijian Zheng and Dr~Fan Chen for their materials-science
guidance and laboratory support, particularly in providing electrospun SBS
substrates and advising on the silver nanoparticle-modified liquid-metal
formulations used across our fabrication trials. This project is supported by
the UGC Funding Scheme (RHCE \& G.73.xx.R006) from The Hong Kong Polytechnic
University.
\end{acks}

\section*{GenAI Usage Disclosure}

In accordance with the ACM Policy on Authorship and the Usage of Generative AI,
we disclose the use of generative AI tools across this research. During figure
preparation, generative tools assisted with photographic tonal balance,
exposure normalization, and panel cropping. For software development, the web
stencil generator prototype was initially authored in vanilla HTML and
JavaScript by a professional developer, and Grok (xAI) was subsequently used to
refactor and modularize the codebase into a React frontend architecture. Large
language models were also used for editorial text polishing, tone calibration,
and grammatical refinement. All underlying research questions, experimental
data, fabrication observations, and conceptual claims were authored, verified,
and finalized by the researchers.

\bibliographystyle{ACM-Reference-Format}
\bibliography{permeasense}

\end{document}